\documentclass[sigconf,natbib=true,nonacm]{acmart}
\setcopyright{none}
\acmDOI{}
\acmISBN{}
\usepackage{soul}
\usepackage{amsmath}
\usepackage{booktabs}
\usepackage{needspace}
\newcommand{\revision}[1]{#1}
\usepackage{pgfplots}
\usepgfplotslibrary{groupplots}
\pgfplotsset{compat=1.18}
\title{BR-Tax-Law: A Test Collection for Statutory Article Retrieval in Brazilian Portuguese}
\author{Jayr Pereira}
\affiliation{\institution{Universidade Federal do Cariri (UFCA)}\city{Juazeiro do Norte}\state{Ceará}\country{Brazil}}
\affiliation{\institution{Universidade Estadual de Campinas (UNICAMP)}\city{Campinas}\state{São Paulo}\country{Brazil}}
\email{jayr.pereira@ufca.edu.br}
\author{Eduardo Seiti de Oliveira}
\affiliation{\institution{Universidade Estadual de Campinas (UNICAMP)}\city{Campinas}\state{São Paulo}\country{Brazil}}
\email{e940011@dac.unicamp.br}
\author{Roberto Lotufo}
\affiliation{\institution{Universidade Estadual de Campinas (UNICAMP)}\city{Campinas}\state{São Paulo}\country{Brazil}}
\affiliation{\institution{NeuralMind.ai}\city{Campinas}\state{São Paulo}\country{Brazil}}
\email{roberto@neuralmind.ai}
\author{Leandro Car\'isio Fernandes}
\affiliation{\institution{Câmara dos Deputados}\city{Brasília}\country{Brazil}}
\email{carisio@gmail.com}
\renewcommand{\shortauthors}{Pereira et al.}
\begin{document}
\begin{abstract}
We introduce BR-Tax-Law, a test collection for retrieving statutory articles in response to Brazilian Portuguese tax questions. It connects questions from the Federal Revenue Service's official guidance to a corpus of complete legal articles, using citation-derived question--article pairs for relevance assessment. The collection provides three primary qrels configurations: binary source citations, graded automatic judgments, and automatic judgments calibrated against a stratified human review. Supplementary human annotations support analysis of contextual usefulness and direct answer support. We characterize the collection through annotator agreement, probability calibration, judgment stability, and retrieval experiments with BM25 and nine embedding models. The seven highest-ranked systems retain their nDCG@10 order across the three qrels configurations, indicating that the relative ordering of the leading systems are stable across these judgment choices. Calibration improves event probability estimates but does not consistently improve agreement on relevance grades. BR-Tax-Law provides a resource for evaluating article-level legal retrieval in Portuguese and studying the effects of alternative relevance judgments.
\end{abstract}
\begin{CCSXML}
<ccs2012><concept><concept_id>10002951.10003317.10003347</concept_id><concept_desc>Information systems~Test collections</concept_desc><concept_significance>500</concept_significance></concept><concept><concept_id>10002951.10003317.10003347.10003350</concept_id><concept_desc>Information systems~Relevance assessment</concept_desc><concept_significance>500</concept_significance></concept></ccs2012>
\end{CCSXML}
\ccsdesc[500]{Information systems~Test collections}
\ccsdesc[500]{Information systems~Relevance assessment}
\keywords{statute retrieval, test collection, Brazilian tax legislation, Portuguese, relevance judgments}
\maketitle
\section{Introduction}

Legal information needs often concern a specific provision within a larger legal instrument. Evaluating systems that retrieve such provisions requires a collection connecting natural-language questions to identifiable statutory articles. Complete articles provide a retrieval unit that preserves the rule together with its paragraphs and other subdivisions, and enables evaluation at a finer level of granularity than entire laws or regulations.

Article-level statutory retrieval has been studied in several jurisdictions~\cite{goebel2025coliee,louis2022bsard,su2024stard,drill2025}. Brazilian legal retrieval resources include Ulysses-RFCorpus, which covers legislative proposals from the Chamber of Deputies~\cite{vitorio2024rfcorpus}; JUÁ-Juris and JurisTCU, which cover jurisprudence; NormasTCU, which covers normative acts of the Federal Court of Accounts~\cite{pereira2026jua,fernandes2026juristcu,fernandes2026normastcu}; and BR-TaxQA-R, which contains Federal Revenue Service question--answer material~\cite{junior2026brtaxqar}. Earlier Brazilian work also linked bar-exam questions to supporting legal articles and explored their retrieval~\cite{delfino2017oab}. Our new dataset addresses a complementary setting: statutory article retrieval for official tax-guidance questions, with complete articles and alternative relevance judgments.

We introduce \textbf{BR-Tax-Law},\footnote{Dataset: \url{https://huggingface.co/datasets/ufca-llms/brtax-law}.} a test collection for statutory article retrieval in Brazilian Portuguese. It contains 548 questions, a corpus of 15,706 complete legal articles, and 1,943 citation-derived question--article pairs. The questions originate from official tax guidance published by the Federal Revenue Service, and cover income, deductions, exemptions, and filing obligations. BR-Tax-Law is based on BR-TaxQA-R~\cite{junior2026brtaxqar}, which provides the source question--answer material; we retain its information needs and reconstruct complete statutory articles as retrieval targets. Retrieval is performed over the full article corpus, including articles not cited by any of the questions.

Constructing the collection also requires deciding what its relevance judgments represent. Legal citations identify the sources referenced in an answer, but do not necessarily distinguish useful background from direct answer support. For example, a provision concerning the registration of usufruct may contextualize a question about taxation of rental income without stating the tax treatment itself. Citation-derived legal retrieval datasets and human validation studies provide precedents for examining these links~\cite{clerc,rampisela2026legalpincite,paul2025ilpcsr}. We therefore preserve the source citations and complement them with judgments about each article's usefulness. Whether these distinctions change retrieval-system comparisons is an empirical question addressed in our characterization of the collection.

BR-Tax-Law provides three primary qrels configurations: binary source citations, graded JEV judgments, and JEV judgments calibrated to the upward-rounded mean of two human annotators. A stratified human review supplies supplementary annotations for analyzing contextual relevance and direct support and for calibrating the JEV judgments. These construction choices are documented alongside agreement, calibration, and stability analyses. Human annotations have selective coverage and are provided for judgment analysis.

Our contributions are:
\begin{itemize}
\item \textbf{An article-level test collection:} BR-Tax-Law connects official Brazilian Portuguese tax questions to complete statutory articles, providing a corpus, queries, three primary qrels configurations, and supplementary human annotations.
\item \textbf{Documented relevance judgments:} a construction protocol that preserves citation provenance and complements it with automated assessment, stratified human review, and human-referenced calibration, with analyses of agreement and judgment stability.
\item \textbf{A baseline evaluation and sensitivity analysis:} reference results for BM25 and nine embedding models, examining how alternative qrels affect retrieval scores and system ordering. The seven leading systems retain their nDCG@10 order across all three configurations, showing that the relative performance of the systems in this experiment do not depend on a single judgment configuration.
\end{itemize}

\section{Related Resources and Relevance Assessment}
\paragraph{Citations as retrieval supervision.}
Legal citations provide naturally occurring links from a legal context to a source document or passage. CLERC constructs retrieval and generation tasks from citation contexts in US case law~\cite{clerc}. LegalPincite supports case- and paragraph-level retrieval from CJEU judgments using citation-derived ground truth with partial expert validation~\cite{rampisela2026legalpincite}. It also distinguishes citation-sourced and human-sourced relevance links. IL-PCSR connects Indian cases to statutes and precedents and complements citation-based evaluation with a human annotation study~\cite{paul2025ilpcsr}. Its assessors identify relevant sources through a search interface, including additional sources beyond those cited. Our work also uses citation-derived links and human assessment, but starts from official tax ``questions and answers'' and examines how each cited statutory article contributes to answering the question.

\paragraph{Article-level statutory retrieval resources.}
Several benchmarks address the retrieval of individual statutory articles in response to natural-language questions. COLIEE's statute law task asks systems to retrieve articles of the Japanese Civil Code needed to answer bar exam questions~\cite{goebel2025coliee}. BSARD pairs questions from Belgian citizens with relevant legislative articles~\cite{louis2022bsard}; STARD uses Chinese legal consultations~\cite{su2024stard}; and DRiLL targets Vietnamese statutory articles~\cite{drill2025}. These resources provide precedents for article-level statutory retrieval across different jurisdictions and query types.

In Brazil, Delfino et al.~\cite{delfino2017oab} introduced a legal question-answering resource with a manually annotated subset of 30 ethics questions linked to supporting articles and explored retrieving those articles using TF-IDF. This provides an earlier example of article-level retrieval in Brazilian law, although its questions originate from bar examinations. The JUÁ benchmark brings together complementary Brazilian legal retrieval collections~\cite{pereira2026jua}, including BR-TaxQA-R, which studies referenced tax question answering through a RAG pipeline~\cite{junior2026brtaxqar}. Our new dataset, \textbf{BR-Tax-Law}, uses this source material to construct a collection of complete statutory articles. A source link identifies an article cited in an answer; a graded judgment expresses whether that article supplies useful context or direct support.

%BSARD and STARD pair natural-language questions with statutory articles, providing closely related retrieval units in other jurisdictions~\cite{louis2022bsard,su2024stard}. JU\'A brings together heterogeneous Brazilian legal retrieval collections~\cite{pereira2026jua}, while BR-TaxQA-R studies referenced tax question answering through a RAG pipeline~\cite{junior2026brtaxqar}. BR-Tax-Law adapts this source material to complete articles and distinguishes citation provenance from answer-oriented usefulness. A source link identifies an article cited in an answer; a graded judgment expresses whether that article supplies useful context or direct support. The workflow preserves both kinds of evidence rather than treating every citation as an equivalent positive judgment.

\paragraph{Automatic judgments and human references.}
Arabzadeh and Clarke compare binary, graded, preference-based, and nugget-based LLM assessment methods, examining both human alignment and retrieval-system rankings~\cite{arabzadeh2025benchmarking}. In Brazilian Portuguese retrieval, the use of LLM- and JEV-generated judgments and their effects on retrieval-system rankings have also been studied~\cite{bencke2024trust,fernandes2026normastcu,fernandes2026jev}. These studies motivate evaluating judgments at both the pair and system levels: agreement on individual grades and stability of model comparisons address different questions. We combine these perspectives with a stratified review that emphasizes low automatic grades and a human-referenced calibration step.

\paragraph{Relevance probability calibration.}
Zhuang et al.~\cite{zhuang2026calibration} study calibrated relevance probabilities through a monotone Platt transformation for binary TREC relevance and expected-F1 list truncation. We reuse this transformation for two cumulative events: useful contribution and direct support. Following Frank and Hall's ordinal decomposition~\cite{frank2001ordinal}, their probabilities are converted into three classes after enforcing coherence. Our use differs in target and purpose: we build graded qrels from citation-derived candidates instead of proposing a new calibration estimator. Combining the calibrated probabilities for the two event maps can change the assigned grades; retrieval runs remain fixed when evaluated against the resulting qrels.

\section{Questions and Legislative Corpus Construction}
\label{sec:collection}
BR-Tax-Law combines natural-language tax questions with a corpus of articles from Brazilian legal instruments. The retrieval task ranks articles from the full corpus for a given question. Each article includes its lower-level provisions and the title of its legal instrument. This section describes the source questions, preparation of the legislative text, and mapping of legal references.

\subsection{Question extraction and selection}
The questions, reference answers, and legal citations originate from \emph{Perguntas e Respostas IRPF 2024}~\cite{receitafederal2024perguntas}, an official personal income tax guidance document published by the Brazilian Federal Revenue Service. BR-TaxQA-R~\cite{junior2026brtaxqar} extracts the question--answer material from this document, and BR-Tax-Law reuses that extraction to construct the retrieval collection. \revision{The source provides 715 question--answer entries. The question text serves as the retrieval query, while the reference answers and legal citations support collection construction and automated relevance assessment.}

We retain questions with at least one identifiable article that can be mapped to the legal corpus. Of the source questions, 119 have no references and 48 have no mapped article, leaving 548 questions. \revision{The released queries preserve the original question numbers and texts. The mapped article links are distributed as citation-based qrels; reference answers and the original citation lists are not included in the release.}

\subsection{Legal-text acquisition and preprocessing}
The legal corpus originates from the legal documents (e.g. laws and regulatory acts) cited in the Federal Revenue Service's questions and answers. In BR-TaxQA-R v2.0, the referenced acts are collected as Word documents and parsed into LexML XML~\cite{lexml2008schema}, which represents the document hierarchy through articles, paragraphs, items, and other subdivisions. The source collection associates each document with its title, legal identifier, and corresponding XML files, including separate files for annexes.

For BR-Tax-Law, we extract complete articles from these structured documents, preserving their lower-level provisions, labels, and paragraph boundaries. Each retrieval unit includes the article text and the title of its legal instrument. This representation keeps the main provision together with its qualifications and exceptions, providing the context needed to assess its contribution to an answer.

The corpus contains 15,706 articles, including articles not cited by any retained question. It covers the supplied laws and regulatory acts supplied with the source collection. Our dataset differs from the original in that the latter associates answers with questions, whereas ours associates legal provisions with the same questions.

The dataset also provides articles in hierarchical form, preserving the relationships between each article and its paragraphs, items, and other subdivisions. This representation supports hierarchical retrieval and access to lower-level provisions with their article context. The experiments reported here retrieve complete articles.

\subsection{Legal-reference mapping}
We restrict citation-derived candidates to references that identify an article, either directly or through a lower-level provision. References to paragraphs, items, and other subdivisions are mapped to their enclosing article, and repeated references within a question are deduplicated. A citation to an entire legal document does not specify which of its articles supports the answer; expanding it to every article would therefore introduce candidate links not explicitly established by the source. Questions containing such references are retained whenever other citations can be mapped to individual articles. This choice prioritizes traceable article-level links, while leaving potentially relevant articles outside the assessed candidate set.

All 548 retained questions have at least one mapped article, yielding 1,943 unique question--article pairs for assessment under the protocol in Section~\ref{sec:design}. The number of linked articles per question ranges from 1 to 42, with median 2 and mean 3.55. Among these questions, 245 also contain references that could not be mapped to specific articles, mainly citations to entire legal instruments; their successfully mapped articles remain included. The other 303 questions have no recorded mapping issues.

\section{Relevance Assessment Protocol}
\label{sec:design}
A legal article cited in a reference answer may provide background context, support part of the answer, or state the rule that resolves the question. Building relevance judgments therefore requires assessing how each candidate article contributes to answer a question. Our protocol begins with automated assessment using JEV, followed by human review of a stratified sample. We then compare the automated judgments with the human annotations and use those annotations to calibrate JEV's probability estimates.

\subsection{Automated relevance judgments}
Our automated annotation uses JEV to assign each question--article pair one of four ordered relevance grades: 0, no useful contribution; 1, useful context without direct answer support; 2, direct support for a pertinent part of the answer; and 3, the central rule or a direct answer to the question's core. For each pair, JEV receives the question, the cleaned reference answer, and the complete article, including its title. None of these inputs is truncated. The instructions require the judgment to be supported by the supplied article, prohibit assumptions about the contents of cross-referenced provisions, and distinguish useful context from mere thematic overlap.

The automated annotation covers all 1,943 question--article pairs and provides the judgments and probabilities used to construct the collection's qrels. The cleaning process removes the explicit bibliography but retains legal references in the answer text. We also preserve the per-class probabilities, predicted grade and JEV's confidence. Table~\ref{tab:jev_grades} summarizes the assigned grades.

% Generated by paper/scripts/build_evidence.py; do not edit.
\begin{table}[t]
\centering
\small
\caption{Four-level JEV judgments on all citation-derived candidate pairs.}
\label{tab:jev_grades}
\begin{tabular}{llrr}
\toprule
Grade & Relevance & Pairs & Share \\
\midrule
0 & No useful contribution & 344 & 17.7\% \\
1 & Useful context & 321 & 16.5\% \\
2 & Partial direct support & 609 & 31.3\% \\
3 & Central rule / direct answer & 669 & 34.4\% \\
\bottomrule
\end{tabular}
\end{table}

\subsection{Stratified human review}
\label{sec:human_review}
Human review initially aimed to validate JEV's relevance judgments. Because the source guidance lists legal foundations for each answer, we expected its cited articles to be relevant in most cases. We therefore prioritized checking whether articles assigned grade 0 by JEV were indeed unhelpful and whether borderline grade-1 judgments reflected useful context or direct answer support. Citation alone was not treated as a confirmed relevance label.

We did not review all question--article pairs. Instead, we included all 344 pairs assigned grade 0 and all 321 pairs assigned grade 1, and randomly sampled 50 pairs without replacement from each of grades 2 and 3. The higher-grade examples broaden the sample across the relevance scale and provide a comparison group for the low-grade review. This selection yielded 765 pairs from 269 questions. The sample is deliberately concentrated on lower grades.

Two annotators, denoted A and B, assess each question--article pair in doccano.\footnote{\url{https://github.com/doccano/doccano}} Human annotators use a three-level relevance scale: 0, no useful contribution; 1, useful context, and 2, direct answer support. They assess each pair based on the question and complete article, without access to the JEV's judgments. For comparison, JEV's four grades are mapped to the same three-level scale by combining grades 2 and 3 into a single direct-support category, equivalent to human grade 2. Agreement is measured using exact agreement and quadratic weighted Cohen's kappa on the reviewed sample.

For the primary calibrated qrels configuration, we consolidate the two human grades using their upward-rounded mean, $\lceil(A+B)/2\rceil$, on the common 0--2 scale. We use annotators A and B separately as alternative calibration references in sensitivity analyses.

\subsection{Probability events and weighting}
Zhuang et al.~\cite{zhuang2026calibration} motivate evaluating relevance probabilities beyond their ability to rank documents. In our setting, the relevance scale captures two related distinctions: whether an article contributes useful information to an answer, and whether that contribution provides direct support rather than context alone. Let $p_i$ denote the probability assigned by JEV to its original grade $i\in\{0,1,2,3\}$, before calibration. On the common human scale $Y\in\{0,1,2\}$, JEV grades 0 and 1 retain their meanings, while grades 2 and 3 are combined as direct support. The corresponding three-class probabilities are therefore $(p_0,p_1,p_2+p_3)$. We express this alignment through two binary events: useful contribution ($Y\geq1$) and direct support ($Y=2$), with JEV probabilities:

\begin{align}
C &: Y\geq 1, & p_C &= 1-p_0,\\
D &: Y=2, & p_D &= p_2+p_3.
\end{align}

Event $C$ represents useful contribution, including context; event $D$ requires direct support. Because the four JEV probabilities sum to one, $1-p_0=p_1+p_2+p_3$. The two events are nested: direct support implies contribution. This representation follows Frank and Hall's decomposition of ordinal classification into cumulative binary events~\cite{frank2001ordinal}. It uses the ordering of the grades without assuming that the distances between adjacent grades are equal. We aim to adjust the automated relevance probabilities and resulting grade assignments to better reflect human judgments, allowing the relative relevance of articles within a question to change (i.e. their relative ranking). A single monotone correction would preserve the order of its input scores. Instead, we fit a separate correction for each cumulative event and reconstruct the class probabilities. This allows changes in the combined relevance scores and assigned grades, although it does not guarantee closer agreement with humans or reproduce their marginal grade frequencies.

The stratified review described in Section~\ref{sec:human_review} gives low-grade pairs greater representation than they have among the 1,943 candidates. To account for this imbalance when evaluating probabilities, each reviewed pair receives an inverse-selection weight $w_i=1/\pi_i$, where $\pi_i$ is its probability of selection. The weights are 1 for JEV grades 0 and 1, 12.18 (609/50) for grade 2, and 13.38 (669/50) for grade 3. We use these weights to compute the Brier score, log loss with probabilities clipped at $10^{-6}$, and expected calibration error over ten fixed-width probability bins (ECE$_{10}$). For example,

\begin{equation}
 \operatorname{Brier}=\frac{\sum_i w_i(p_i-y_i)^2}{\sum_i w_i}.
\end{equation}

The weighted sample represents the 1,943 citation-derived candidates under the sampling design. Small high-score strata samples make the estimates sensitive to a few judgments.

\subsection{Question-disjoint calibration}
\label{sec:calibration}
Calibration addresses a different question from citation mapping and grading: whether JEV's estimated event probabilities match the human judgments. It adjusts JEV probabilities to better match these judgments. For a human grade $Y_i\in\{0,1,2\}$, we define two binary targets: any useful contribution ($(Y_i\geq1)$, correspondig to event $C$), and direct answer support ($(Y_i=2)$, corresponding to event $D$). Let $p$ denote the probability assigned by JEV to the corresponding event. We fit a separate Platt map for each event:

\begin{align}
 g_C(p)&=\sigma(a_C\operatorname{logit}(p)+b_C),\\
 g_D(p)&=\sigma(a_D\operatorname{logit}(p)+b_D),
\end{align}

with $a_C,a_D>0$. Each map has its own pair of parameters and minimizes weighted binary log loss against its corresponding human targets, using $w_i=1/\pi_i$ based on the review selection probabilities. The primary configuration fits the maps against the upward-rounded mean of the two human judgments. We also repeat the fitting procedure separately using annotator A's and B's judgments for sensitivity analysis. Input probabilities are clipped to $[10^{-6},1-10^{-6}]$ before applying the logit. We use the Platt transformation examined by Zhuang et al.~\cite{zhuang2026calibration}.

The 765 human-reviewed pairs correspond to 269 questions, some of which also have candidate articles without human judgments. We divide these questions into five folds. In each round, both event maps are fitted using the reviewed pairs from four folds and applied to all candidate articles associated with questions in the remaining fold, including those without human judgments. We repeat this process until each fold has been held out once, ensuring that no human judgments from a question are used to fit the maps applied to that question. For the remaining questions, which have no human annotations, we apply maps fitted using all 765 reviewed pairs. At the end of this process, all 1,943 candidate question--article pairs receive calibrated probabilities based on the original JEV probabilities. Agreement with human judgments can only be assessed for the 765 reviewed pairs.

\paragraph{Bootstrap protocol.}
To assess calibration stability, we draw 1,000 bootstrap samples of 269 questions with replacement from the reviewed set, retaining all reviewed pairs for each sampled question. We multiply the fixed inverse-selection weights by the number of times a question is drawn and refit both event maps for each human reference. The original five folds remain fixed: reviewed questions are excluded from their own fitting fold, while questions outside the review use the full resampled review fit. For each replicate, we apply the coherence correction and grade-assignment rule from Section~\ref{sec:ordinal_conversion} to all 1,943 candidates and compare the grades with those obtained from the original review.
\section{Qrels Variants and Provenance}
\label{sec:qrels}
\subsection{Release judgment variants}
The dataset includes three primary qrels configurations, all based on the same 548 questions and 1,943 candidate pairs.\emph{Citation-based binary qrels} assign a relevance value of 1 to each question–article link extracted from the official questions and answers. They reflect the legal citations in the source material, not an independent assessment of whether the cited articles are useful. Articles not cited in the source remain unjudged. \emph{JEV qrels} contain the automated judgments on a three-level scale, with the two direct-support grades merged. \emph{Human-mean-calibrated JEV qrels} use the upward-rounded mean of the two annotators' judgments as the calibration reference. The resulting probabilities are then converted into relevance grades, as described in Section~\ref{sec:ordinal_conversion}.

The judgments provided by annotators A and B, along with their consolidated reference, are supplementary data. They cover 765 sampled pairs from 269 questions, with a greater proportion of pairs initially assigned low JEV grades. These annotations are intended for analyzing the automated judgments and the calibration process. Since only a subset of candidate pairs was reviewed, they do not provide sufficient coverage for a fair comparison across the collection. Table~\ref{tab:qrels} distinguishes the three primary qrels configurations from the supplementary annotations. Calibrations using the judgments of A and B separately, as well as the native-probability argmax, are reported only in internal sensitivity analyses.

All three primary configurations retain explicit zero judgments and include the same 548 questions, even when a question has no positive judgments. Citation-based qrels contain at least one positive article for every question. In contrast, JEV qrels leave six questions without a positive candidate, while human-mean-calibrated JEV qrels leave only one.

% Generated by paper/scripts/build_evidence.py; do not edit.
\begin{table}[t]
\centering
\small
\caption{Alternative qrels: coverage and grade counts. Citations encode provenance only; human variants cover only reviewed pairs. Calibrated variants use the complete JEV annotation.}
\label{tab:qrels}
\begin{tabular}{lrrrrr}
\toprule
Variant & Pairs & Queries & 0 & 1 & 2 \\
\midrule
Citations (binary) & 1943 & 548 & 0 & 1943 & 0 \\
JEV & 1943 & 548 & 344 & 321 & 1278 \\
Cal. human mean & 1943 & 548 & 187 & 631 & 1125 \\
Human A (suppl.) & 765 & 269 & 293 & 352 & 120 \\
Human B (suppl.) & 765 & 269 & 444 & 144 & 177 \\
Human mean (suppl.) & 765 & 269 & 250 & 335 & 180 \\
\bottomrule
\end{tabular}
\end{table}

\subsection{From calibrated events to integer judgments}
\label{sec:ordinal_conversion}
Starting from the probabilities calibrated as described in Section~\ref{sec:calibration}, we construct the human-mean-calibrated JEV qrels in two steps. Let $c$ denote the calibrated probability of useful contribution and $d$ the calibrated probability of direct answer support. Since these probabilities are calibrated independently, they may not satisfy the expected relationship between the two events. We therefore first ensure that these probabilities are coherent, then assign one of three grades: 0, no useful contribution; 1, useful context, and 2, direct answer support. The same conversion is used with A and B separately in the sensitivity analyses.

\paragraph{1. Project cumulative probabilities for coherence.}
Direct support implies useful contribution, so a coherent distribution must satisfy $d\leq c$, since direct support is a subset of useful contribution. However, fitting the two probabilities independently can violate this condition. For example, a probability of 0.60 for useful contribution and 0.80 for direct support is inconsistent. In such cases, we replace both probabilities with their mean, 0.70. Pairs that already satisfy the condition are left unchanged. The corrected probabilities, $\widetilde c$ and $\widetilde d$, are:

\begin{equation}
(\widetilde c,\widetilde d)=
\begin{cases}
(c,d), & d\leq c,\\
((c+d)/2,(c+d)/2), & d>c.
\end{cases}
\end{equation}

This is the equal-weight Euclidean projection onto $0\leq d\leq c\leq1$. The corrected class probabilities follow directly from the definitions of the two nested events. Useful contribution consists of two mutually exclusive classes: context and direct answer support. The probability of context is therefore the probability of useful contribution minus the probability of direct support, while the probability of no useful contribution is the complement of useful contribution. Thus:

\begin{align}
 q_0&=1-\widetilde c, & q_1&=\widetilde c-\widetilde d, & q_2&=\widetilde d.
\end{align}

where $q_i$, for $i\in\{0,1,2\}$, denotes the corrected probability of relevance grade $i$. We derive class probabilities following Frank and Hall~\cite{frank2001ordinal}, who estimate cumulative probabilities with binary classifiers. In our case, we calibrate the cumulative probabilities supplied by JEV. Coherence projection is an additional step in our pipeline. It ensures that the corrected class probabilities $q_i$ are nonnegative and sum to one. When the direct-support probability exceeds the useful-contribution probability, averaging them makes the contextual probability $q_1$ equal to zero. This correction produces a valid corrected probability distribution, but does not by itself establish multiclass calibration.

In the Human-mean-calibrated JEV qrels, all 1,943 pairs undergo calibration; only 79 pairs (4.1\%) require the additional coherence correction because their calibrated direct-support probability exceeds their contribution probability. The separate sensitivity analyses using annotators A and B require this correction for 5 and 502 pairs, respectively.

\paragraph{2. Export the most probable class.}
Following the maximum-probability decision rule in Frank and Hall~\cite{frank2001ordinal}, each question--article pair is assigned the grade with the highest class probability. Exact ties favor the lower grade. For example, class probabilites $(q_0,q_1,q_2)=(0.10,0.30,0.60)$ produces grade 2 (direct answer support), while its expected grade is 1.50. The released qrels contain the integer grades, while the probabilities are retained as supplementary metadata.

Each fitted Platt map preserves the probability ordering of its event before coherence correction. However, combining the two separately calibrated events and assigning a class can change the relative relevance scores and the resulting relevance grades (qrels).
\section{Assessment Quality and Coverage}
\label{sec:judgment_results}
We assess the judgments from three angles: agreement between annotators and the decision model, the effect of calibration on probabilities and assigned grades, and the stability of calibrated judgments under resampling of the human review.

\subsection{Human agreement and contextual relevance}
\label{sec:human_agreement}
The human annotators A and B differ in how they distinguish useful context from direct answer support and irrelevance. They assign the same grade to 431 of the 765 reviewed question--article pairs (56.3\%). Most disagreements concern adjacent grades: only 34 pairs receive a grade of 0 from one annotator and 2 from the other. The clearest difference concerns the use of the contextual category (grade 1), which A assigns to 352 pairs and B to 144 (Table~\ref{tab:humans}). Agreement between the annotators, measured by quadratic weighted kappa, is 0.523.

% Generated by paper/scripts/build_evidence.py; do not edit.
\begin{table}[t]
\centering
\small
\caption{Human judgments on the common 0--2 scale. Rows: annotator A; columns: annotator B. Sample counts, without population weighting.}
\label{tab:humans}
\begin{tabular}{lrrr}
\toprule
A $\backslash$ B & 0 & 1 & 2 \\
\midrule
0 & 250 & 30 & 13 \\
1 & 173 & 98 & 81 \\
2 & 21 & 16 & 83 \\
\bottomrule
\end{tabular}
\end{table}

Table~\ref{tab:human_strata} compares the four-level judgments produced by JEV with the three-level assessments assigned by human annotators A and B. Among the 344 pairs that JEV assigned grade 0 (no useful contribution), A considers 137 (39.8\%) useful as context (grade 1) or as direct support (grade 2), while B considers 63 (18.3\%) useful. The annotators also disagree with JEV's grade 1 (useful context) judgments in both directions. Among the 321 pairs assigned this grade by JEV, A considers 80 to have no useful contribution (grade 0) and 49 to provide direct support (grade 2). B assigns grade 0 to 150 pairs and grade 2 to 85.

The highest JEV grade receives more consistent support from the human annotators. Among the 50 sampled pairs assigned grade 3 by JEV, A considers none as no useful contribution (grade 0), while B considers only one (2\%). A classifies 41 pairs as direct answer support (grade 2) and nine as useful context (grade 1), whereas B classifies 49 as direct answer support (grade 2).

% Generated by paper/scripts/build_evidence.py; do not edit.
\begin{table}[t]
\centering
\small
\caption{Human grades by JEV sampling stratum. A/B columns give counts on the common 0--2 scale. All JEV-0/1 pairs were reviewed; JEV-2/3 rows each contain a random sample of 50.}
\label{tab:human_strata}
\begin{tabular}{rrrrrrrr}
\toprule
JEV & Pairs & A:0 & A:1 & A:2 & B:0 & B:1 & B:2 \\
\midrule
0 & 344 & 207 & 124 & 13 & 281 & 44 & 19 \\
1 & 321 & 80 & 192 & 49 & 150 & 86 & 85 \\
2 & 50 & 6 & 27 & 17 & 12 & 14 & 24 \\
3 & 50 & 0 & 9 & 41 & 1 & 0 & 49 \\
\bottomrule
\end{tabular}
\end{table}

Table~\ref{tab:agreement} reports agreement between the human annotators and between JEV and each annotator. Despite their different use of the relevance categories, both annotators show similar levels of agreement with JEV.After mapping JEV's selected four-level label to the common three-level scale, exact agreement is 59.7\% with A and 57.5\% with B, with quadratic weighted kappa values of 0.511 and 0.529, respectively. Comparing JEV with the upward-rounded human mean yields 58.6\% exact agreement and a quadratic weighted kappa of 0.542.

% Generated by paper/scripts/build_evidence.py; do not edit.
\begin{table}[t]
\centering
\small
\caption{Human--human and JEV--human agreement on the common 0--2 scale (765 reviewed pairs). JEV grades 2/3 are merged; mean $\uparrow$ is the upward-rounded human mean. Metrics are unweighted.}
\label{tab:agreement}
\begin{tabular}{lrr}
\toprule
Comparison & Exact & $\kappa_w$ \\
\midrule
A vs. B & 56.3\% & 0.523 \\
JEV vs. A & 59.7\% & 0.511 \\
JEV vs. B & 57.5\% & 0.529 \\
JEV vs. Mean $\uparrow$ & 58.6\% & 0.542 \\
\bottomrule
\end{tabular}
\end{table}

\subsection{Calibration and automatic class decisions}

Calibration can affect both the probabilities assigned to an article and the relevance grade selected from them. We evaluate these effects separately: first, whether the probabilities better match the human judgments; second, whether selecting a grade from the corrected probabilities improves agreement. Both comparisons use the 765 reviewed pairs, with each question excluded from the data used to fit its calibration maps. We repeat the analysis against annotator A, annotator B, and their upward-rounded mean, the reference used for the primary calibrated qrels.

\begin{figure*}[t]
\centering
\begin{tikzpicture}
\begin{axis}[width=.46\textwidth,height=5.1cm,xmin=0,xmax=1,ymin=0,ymax=1,
xlabel={Predicted probability},ylabel={Observed frequency},title={Annotator A},
tick label style={font=\small},label style={font=\small},title style={font=\small},
legend style={font=\scriptsize,at={(0.02,0.98)},anchor=north west},grid=major]
\addplot[gray,dotted,forget plot] coordinates {(0,0) (1,1)};
\addplot[orange!85!black,dashed,mark=*,mark size=1.6pt] coordinates {(0.038940,0.027650) (0.142463,0.067164) (0.251085,0.077519) (0.343636,0.163636) (0.450426,0.152939) (0.552467,0.318853) (0.641034,0.247460) (0.749757,0.135645) (0.849919,0.330619) (0.973448,0.781657)};
\addlegendentry{Native}
\addplot[blue!75!black,solid,mark=*,mark size=1.6pt] coordinates {(0.057688,0.029851) (0.148125,0.112045) (0.244836,0.306533) (0.346884,0.132463) (0.453881,0.503446) (0.558816,0.752834) (0.666325,0.769777) (0.760267,0.610959) (0.994989,0.949548)};
\addlegendentry{Calibrated (OOF)}
\end{axis}
\end{tikzpicture}
\hfill
\begin{tikzpicture}
\begin{axis}[width=.46\textwidth,height=5.1cm,xmin=0,xmax=1,ymin=0,ymax=1,
xlabel={Predicted probability},ylabel={Observed frequency},title={Annotator B},
tick label style={font=\small},label style={font=\small},title style={font=\small},
legend style={font=\scriptsize,at={(0.02,0.98)},anchor=north west},grid=major]
\addplot[gray,dotted,forget plot] coordinates {(0,0) (1,1)};
\addplot[orange!85!black,dashed,mark=*,mark size=1.6pt] coordinates {(0.038940,0.027650) (0.142463,0.104478) (0.251085,0.186047) (0.343636,0.245455) (0.450426,0.351540) (0.552467,0.405734) (0.641034,0.371191) (0.749757,0.382603) (0.849919,0.669381) (0.973448,0.895192)};
\addlegendentry{Native}
\addplot[blue!75!black,solid,mark=*,mark size=1.6pt] coordinates {(0.046443,0.030172) (0.148625,0.126638) (0.242816,0.295858) (0.344486,0.350064) (0.443040,0.500806) (0.552390,0.459387) (0.663857,0.708612) (0.750292,0.889403) (0.854833,0.755734) (0.959929,0.945591)};
\addlegendentry{Calibrated (OOF)}
\end{axis}
\end{tikzpicture}
\caption{Weighted reliability diagrams for direct support using the complete annotation protocol. Dashed orange: native probabilities; solid blue: out-of-fold calibrated probabilities after coherence projection. Each point summarizes a nonempty probability interval of width 0.1 across the 765 reviewed pairs: the horizontal coordinate is the weighted mean predicted probability, and the vertical coordinate is the weighted proportion assigned grade 2 by the panel's annotator. Both use inverse-selection weights. The diagonal represents perfect calibration; points below it indicate overestimation and points above it underestimation. Intervals are formed separately for each curve and can contain different pairs.}
\label{fig:calibration}
\Description{Native and calibrated reliability curves against annotators A and B.}
\end{figure*}
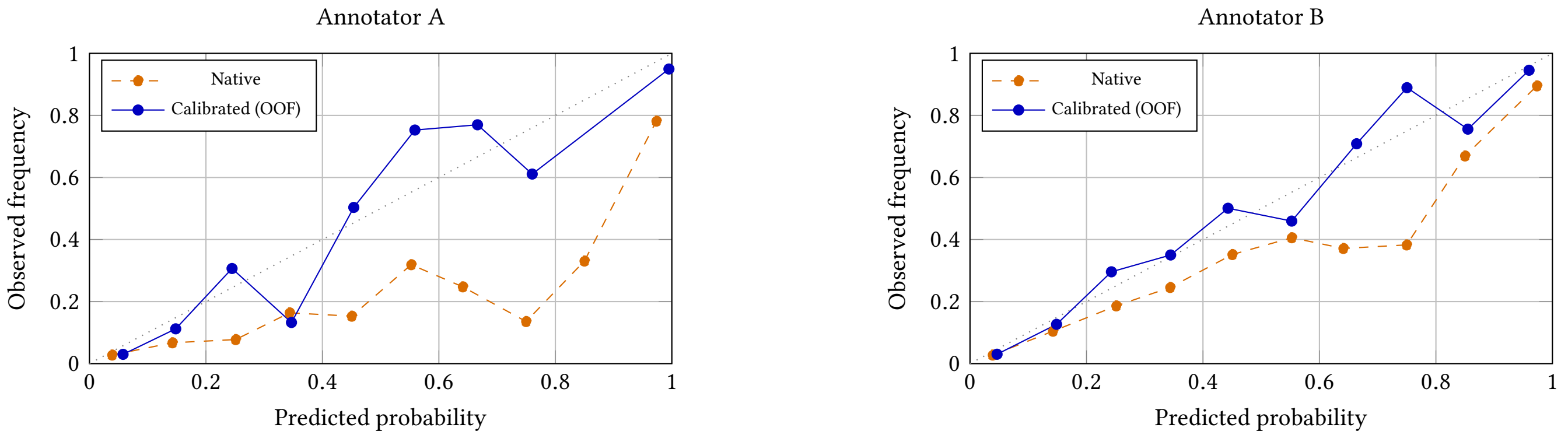

Table~\ref{tab:calibration} reports the probability results before and after calibration with coherence correction, using inverse-selection weights to account for the stratified review. The Brier score decreases for both useful contribution and direct support against all three references. The reductions are larger for direct support, particularly against A, where the score falls from 0.214 to 0.143. \revision{Figure~\ref{fig:calibration} illustrates this effect. The diagonal represents perfect calibration, where predicted probabilities equal observed frequencies. The native curves generally lie below it: JEV assigns higher direct-support probabilities than the frequencies observed in the human judgments, indicating overestimation. The calibrated curves reduce this tendency, although deviations remain.}

% Generated by paper/scripts/build_evidence.py; do not edit.
\begin{table}[t]
\centering
\small
\caption{Weighted probability metrics, native/calibrated with coherence projection. Lower is better. Five question-disjoint folds; complete annotation protocol.}
\label{tab:calibration}
\begin{tabular}{llrrr}
\toprule
Event & Ref. & Brier & Log loss & ECE$_{10}$ \\
\midrule
Contrib. & A & 0.103/0.100 & 0.329/0.312 & 0.049/0.031 \\
Contrib. & B & 0.159/0.153 & 0.799/0.497 & 0.134/0.107 \\
Contrib. & Mean $\uparrow$ & 0.079/0.078 & 0.266/0.266 & 0.044/0.027 \\
Direct & A & 0.214/0.143 & 0.762/0.457 & 0.225/0.084 \\
Direct & B & 0.149/0.135 & 0.476/0.418 & 0.105/0.047 \\
Direct & Mean $\uparrow$ & 0.137/0.127 & 0.437/0.398 & 0.092/0.041 \\
\bottomrule
\end{tabular}
\end{table}

% Generated from weighted out-of-fold qrels probabilities.

To compare relevance grades, we select the most probable class before and after calibration. Before selection, JEV's two direct-support probabilities are combined to match the human scale. This differs from Section~\ref{sec:human_agreement}, where the classes are combined after JEV has selected a label. Here, keeping the decision rule fixed allows us to assess the effect of calibration and coherence correction.

Calibration produces more exact matches with the human judgments, but quadratic weighted kappa decreases (Table~\ref{tab:ordinal_eval}). Against the upward-rounded human mean, exact agreement rises from 59.1\% to 60.5\%, while kappa falls from 0.571 to 0.530. The two measures capture different aspects of agreement: kappa also considers disagreement severity and the grade distributions. Better probability estimates therefore do not consistently produce better agreement on relevance grades.

% Generated by paper/scripts/build_evidence.py; do not edit.
\begin{table}[t]
\centering
\small
\caption{Uncalibrated/calibrated three-class argmax on the same 765 reviewed pairs. Exact and kappa are unweighted; weighted exact uses inverse selection weights. Full-coverage JEV annotation.}
\label{tab:ordinal_eval}
\begin{tabular}{lrrr}
\toprule
Ref. & Exact (\%) & $\kappa_w$ & Wt. exact (\%) \\
\midrule
A & 57.9/62.6 & 0.525/0.522 & 58.7/69.3 \\
B & 59.9/66.1 & 0.548/0.448 & 68.6/68.8 \\
Mean $\uparrow$ & 59.1/60.5 & 0.571/0.530 & 69.4/73.5 \\
\bottomrule
\end{tabular}
\end{table}

\Needspace{7\baselineskip}
\subsection{Stability under question-cluster resampling}
We next ask how much the calibrated qrels depend on which questions receive human review. This analysis holds the observed human judgments fixed and varies their representation in the calibration sample. Its purpose is to assess the sensitivity of the resulting grades to the reviewed questions.

We repeatedly resample the reviewed questions, refit the calibration, and measure how often the resulting grades differ from the original calibrated qrels. Each question is sampled together with all its reviewed articles, preserving the grouping of the annotations. \revision{For each of the 1,000 bootstrap samples, we refit the calibration maps and reassign relevance grades using the procedure described in Section~\ref{sec:calibration}.}

\begin{figure*}[t]
\centering
\resizebox{\textwidth}{!}{\begin{tikzpicture}
\begin{groupplot}[group style={group size=3 by 1,horizontal sep=.75cm},width=7.5cm,height=6.1cm,
xmin=0,xmax=30,ymin=0,ymax=275,
xlabel={Qrels grades changed (\%)},xtick distance=5,grid=major,grid style={gray!15},tick label style={font=\small},label style={font=\small},title style={font=\bfseries},axis on top]
\nextgroupplot[title={Annotator A},ylabel={Bootstrap replicates}]
\addplot[ybar interval,fill=blue!65!black!30,draw=blue!65!black,line width=.3pt] coordinates {(0,0) (1,1) (2,61) (3,100) (4,110) (5,118) (6,117) (7,95) (8,60) (9,60) (10,62) (11,62) (12,34) (13,24) (14,23) (15,25) (16,15) (17,10) (18,8) (19,2) (20,2) (21,3) (22,6) (23,1) (24,0) (25,1) (26,0) (27,0) (28,0) (29,0) (30,0) (31,0)};
\addplot[black,thick] coordinates {(7.927431806484818,0) (7.927431806484818,275)};
\addplot[black,dashed] coordinates {(2.521873391662378,0) (2.521873391662378,275)};
\addplot[black,dashed] coordinates {(17.551466803911474,0) (17.551466803911474,275)};
\node[anchor=north east,fill=white,inner sep=3pt,font=\small,align=left] at (rel axis cs:.98,.97) {\tikz[baseline=-.5ex]{\draw[black,thick] (0pt,0pt)--(18pt,0pt);}\ Mean: 7.9\%\\\tikz[baseline=-.5ex]{\draw[black,dashed] (0pt,0pt)--(18pt,0pt);}\ 95\% percentile: 2.5--17.6\%};
\nextgroupplot[title={Annotator B},ylabel={}]
\addplot[ybar interval,fill=orange!85!black!30,draw=orange!85!black,line width=.3pt] coordinates {(0,0) (1,67) (2,213) (3,195) (4,184) (5,118) (6,75) (7,60) (8,29) (9,22) (10,13) (11,8) (12,3) (13,2) (14,1) (15,2) (16,3) (17,1) (18,0) (19,2) (20,0) (21,0) (22,0) (23,1) (24,0) (25,1) (26,0) (27,0) (28,0) (29,0) (30,0) (31,0)};
\addplot[black,thick] coordinates {(4.6698404529078745,0) (4.6698404529078745,275)};
\addplot[black,dashed] coordinates {(1.59547092125579,0) (1.59547092125579,275)};
\addplot[black,dashed] coordinates {(10.860782295419453,0) (10.860782295419453,275)};
\node[anchor=north east,fill=white,inner sep=3pt,font=\small,align=left] at (rel axis cs:.98,.97) {\tikz[baseline=-.5ex]{\draw[black,thick] (0pt,0pt)--(18pt,0pt);}\ Mean: 4.7\%\\\tikz[baseline=-.5ex]{\draw[black,dashed] (0pt,0pt)--(18pt,0pt);}\ 95\% percentile: 1.6--10.9\%};
\nextgroupplot[title={Human mean (rounded up)},ylabel={}]
\addplot[ybar interval,fill=teal!75!black!30,draw=teal!75!black,line width=.3pt] coordinates {(0,10) (1,145) (2,262) (3,202) (4,143) (5,94) (6,70) (7,34) (8,21) (9,10) (10,7) (11,1) (12,1) (13,0) (14,0) (15,0) (16,0) (17,0) (18,0) (19,0) (20,0) (21,0) (22,0) (23,0) (24,0) (25,0) (26,0) (27,0) (28,0) (29,0) (30,0) (31,0)};
\addplot[black,thick] coordinates {(3.833247555326814,0) (3.833247555326814,275)};
\addplot[black,dashed] coordinates {(1.1322696860524961,0) (1.1322696860524961,275)};
\addplot[black,dashed] coordinates {(8.492022645393721,0) (8.492022645393721,275)};
\node[anchor=north east,fill=white,inner sep=3pt,font=\small,align=left] at (rel axis cs:.98,.97) {\tikz[baseline=-.5ex]{\draw[black,thick] (0pt,0pt)--(18pt,0pt);}\ Mean: 3.8\%\\\tikz[baseline=-.5ex]{\draw[black,dashed] (0pt,0pt)--(18pt,0pt);}\ 95\% percentile: 1.1--8.5\%};
\end{groupplot}
\end{tikzpicture}
% End bootstrap plot
}
\caption{Sensitivity of calibrated qrels to 1,000 question-cluster bootstrap replicates. Each panel shows the distribution of the percentage of relevance grades that change relative to the saved baseline across the bootstrap replicates, when calibration is fitted to annotator A, annotator B, or their upward-rounded mean. Solid lines indicate means; dashed lines delimit the 95\% percentile intervals. Histograms use one-percentage-point bins and common axes. These changes measure sensitivity to resampling, not annotation errors.}
\label{fig:bootstrap_stability}
\Description{Three histograms compare the fraction of changed grades under bootstrap resampling. Mean changes are 7.9 percent for A, 4.7 percent for B, and 3.8 percent for the upward-rounded human mean.}
\end{figure*}
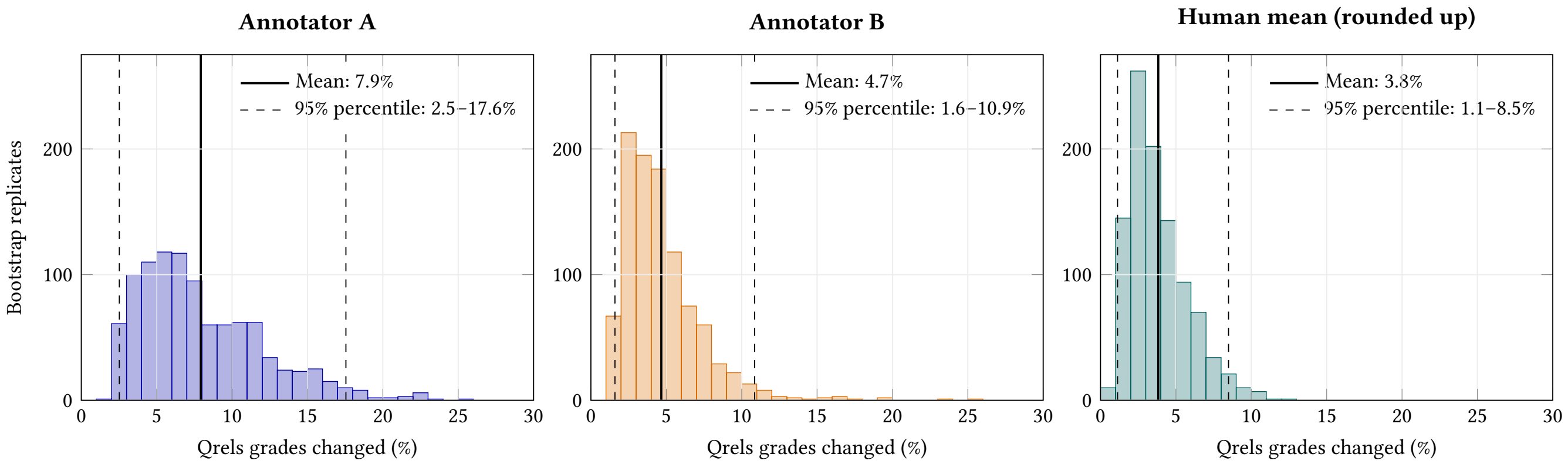

Figure~\ref{fig:bootstrap_stability} shows the percentage of changed grades in each replicate. Calibration against the upward-rounded human mean produces the lowest average change rate, 3.8\%, compared with 7.9\% for A and 4.7\% for B. The consolidated reference therefore yields the most stable qrels under this resampling procedure. Its variation is concentrated in a subset of pairs: 236 of the 1,943 pairs change grade in more than 10\% of replicates.

These results measure sensitivity to the reviewed sample, not annotation accuracy. A grade that rarely changes under resampling is not necessarily correct, so the greater stability of the consolidated reference does not establish its superiority over either annotator's judgments.

\section{Retrieval Baselines}
\label{sec:retrieval}

\subsection{Runs and evaluation protocol}

We evaluate BM25~\cite{robertson2009bm25}, supplied through the Anserini adapter, and nine embedding models on the BR-Tax-Law article corpus. We selected the embedding models from among the highest-ranked systems on the JU\'A leaderboard at the time of the experiments~\cite{pereira2026jua}: Qwen3-Embedding 4B and 8B~\cite{zhang2025qwenembedding}, Ju\'a-4B mixed and legal-only variants fine-tuned for Brazilian Portuguese legal retrieval~\cite{pereira2026domainretrieval}, three sizes of Harrier OSS v1~\cite{microsoft2026harrier}, and EmbeddingGemma-300M~\cite{vera2025embeddinggemma} and EmbeddingGemma-2~\cite{vera2026embeddinggemma2}. The rankings analyzed here were generated for BR-Tax-Law's questions and articles.

We evaluate all ten systems on the same 548 questions and using three qrels configurations: citation-based binary labels, JEV grades, and JEV calibrated to the human mean. Human annotations are excluded from retrieval evaluation because of their incomplete, stratified coverage.

We compute nDCG@10, MRR@10, and R@1000 using BEIR's evaluation implementation~\cite{thakur2021beir}, averaging over all 548 questions. nDCG uses the relevance grade as linear gain; MRR and recall treat grades above zero as relevant, including contextual articles. Questions without positive judgments remain in the evaluation and contribute zero to the averages. We use the same retrieved document rankings to evaluate all three qrels configurations.

\subsection{Model ordering and judgment sensitivity}
We now examine the downstream question: whether moving from citation links to automatic and calibrated grades changes the comparative conclusions drawn from the same retrieval runs. Table~\ref{tab:retrieval_ndcg10} reports nDCG@10, MRR@10, and R@1000 for all three primary qrels configurations.

% Generated from the saved non-human retrieval evidence.
\begin{table*}[t]
\centering
\small
\setlength{\tabcolsep}{4pt}
\caption{Retrieval effectiveness on BR-Tax-Law across three qrels configurations (548 questions). N: nDCG@10; M: MRR@10; R: R@1000. Numbers in parentheses indicate ranks within each column; equal values at full precision share a rank. Citations use binary labels; calibrated JEV uses the upward-rounded human mean.}
\label{tab:retrieval_ndcg10}
\begin{tabular}{@{}l|rrr|rrr|rrr@{}}
\toprule
& \multicolumn{3}{c|}{Citations} & \multicolumn{3}{c|}{JEV} & \multicolumn{3}{c}{Calibrated JEV} \\
\cmidrule(lr){2-4}\cmidrule(lr){5-7}\cmidrule(lr){8-10}
Model & N & M & R & N $\downarrow$ & M & R & N & M & R \\
\midrule
EmbeddingGemma-300M & \textbf{0.409} {\scriptsize (1)} & \textbf{0.493} {\scriptsize (1)} & 0.891 {\scriptsize (5)} & \textbf{0.424} {\scriptsize (1)} & \textbf{0.490} {\scriptsize (1)} & 0.907 {\scriptsize (5)} & \textbf{0.421} {\scriptsize (1)} & \textbf{0.492} {\scriptsize (1)} & 0.901 {\scriptsize (5)} \\
Qwen3-Embedding-8B & 0.395 {\scriptsize (2)} & 0.448 {\scriptsize (3)} & \textbf{0.919} {\scriptsize (1)} & 0.408 {\scriptsize (2)} & 0.446 {\scriptsize (3)} & \textbf{0.934} {\scriptsize (1)} & 0.404 {\scriptsize (2)} & 0.447 {\scriptsize (3)} & \textbf{0.929} {\scriptsize (1)} \\
Qwen3-Embedding-4B & 0.393 {\scriptsize (3)} & 0.455 {\scriptsize (2)} & 0.906 {\scriptsize (3)} & 0.407 {\scriptsize (3)} & 0.451 {\scriptsize (2)} & 0.923 {\scriptsize (3)} & 0.403 {\scriptsize (3)} & 0.451 {\scriptsize (2)} & 0.918 {\scriptsize (3)} \\
Harrier OSS v1 27B & 0.348 {\scriptsize (4)} & 0.411 {\scriptsize (4)} & 0.916 {\scriptsize (2)} & 0.360 {\scriptsize (4)} & 0.408 {\scriptsize (4)} & 0.933 {\scriptsize (2)} & 0.356 {\scriptsize (4)} & 0.408 {\scriptsize (4)} & 0.925 {\scriptsize (2)} \\
Ju\'a-4B-mixed & 0.337 {\scriptsize (5)} & 0.398 {\scriptsize (5)} & 0.892 {\scriptsize (4)} & 0.347 {\scriptsize (5)} & 0.395 {\scriptsize (5)} & 0.913 {\scriptsize (4)} & 0.344 {\scriptsize (5)} & 0.397 {\scriptsize (5)} & 0.904 {\scriptsize (4)} \\
Harrier OSS v1 270M & 0.332 {\scriptsize (6)} & 0.393 {\scriptsize (7)} & 0.853 {\scriptsize (7)} & 0.344 {\scriptsize (6)} & 0.390 {\scriptsize (7)} & 0.871 {\scriptsize (8)} & 0.340 {\scriptsize (6)} & 0.390 {\scriptsize (7)} & 0.863 {\scriptsize (7)} \\
Harrier OSS v1 0.6B & 0.324 {\scriptsize (7)} & 0.397 {\scriptsize (6)} & 0.850 {\scriptsize (8)} & 0.338 {\scriptsize (7)} & 0.394 {\scriptsize (6)} & 0.871 {\scriptsize (7)} & 0.334 {\scriptsize (7)} & 0.394 {\scriptsize (6)} & 0.861 {\scriptsize (8)} \\
BM25 (Anserini) & 0.304 {\scriptsize (10)} & 0.373 {\scriptsize (9)} & 0.833 {\scriptsize (10)} & 0.316 {\scriptsize (8)} & 0.370 {\scriptsize (9)} & 0.851 {\scriptsize (10)} & 0.313 {\scriptsize (8)} & 0.373 {\scriptsize (9)} & 0.843 {\scriptsize (10)} \\
EmbeddingGemma-2 & 0.306 {\scriptsize (8)} & 0.384 {\scriptsize (8)} & 0.837 {\scriptsize (9)} & 0.315 {\scriptsize (9)} & 0.379 {\scriptsize (8)} & 0.854 {\scriptsize (9)} & 0.311 {\scriptsize (10)} & 0.380 {\scriptsize (8)} & 0.848 {\scriptsize (9)} \\
Ju\'a-4B-legal-only & 0.305 {\scriptsize (9)} & 0.366 {\scriptsize (10)} & 0.869 {\scriptsize (6)} & 0.314 {\scriptsize (10)} & 0.363 {\scriptsize (10)} & 0.892 {\scriptsize (6)} & 0.312 {\scriptsize (9)} & 0.365 {\scriptsize (10)} & 0.882 {\scriptsize (6)} \\
\bottomrule
\end{tabular}
\end{table*}

The seven highest-ranked systems retain exactly the same nDCG@10 order across all three qrels configurations. Thus, the relative ordering of the systems is stable when citation-based binary judgments are replaced by JEV grades or human-mean-calibrated grades, despite changes in absolute metric values. Relative to native JEV nDCG@10, Spearman's rank correlation is 0.964 for citations and 0.988 for human-mean-calibrated labels. Kendall's $\tau$ is 0.911 for citations versus JEV, 0.956 for citations versus human-mean-calibrated JEV, and 0.956 for JEV versus human-mean-calibrated JEV. All rank changes are confined to positions eight through ten, occupied by BM25, EmbeddingGemma-2, and the legal-only Juá variant. 

The stable system ordering also qualifies the practical benefit of constructing graded judgments in this collection. For the ten systems examined here, citation-based binary qrels preserve the relative ordering of systems obtained with automated and calibrated judgments. They therefore provide a simpler evaluation reference when the objective is to distinguish the leading systems by aggregate nDCG@10. Our results do not establish that automated grading or calibration is necessary for that purpose.

This agreement at the system level does not make the underlying judgments interchangeable. Citation links record the sources referenced in an answer, whereas the graded variants distinguish contextual usefulness from direct support. Different judgments can yield similar aggregate system orderings even when they assign different relevance to individual articles. All three configurations also share the same citation-derived candidate pool, and the calibrated judgments originate from JEV probabilities. The observed stability is therefore conditional on these shared inputs and the evaluated systems; whether it extends to other collections, systems, or question-level comparisons remains untested.

Changing qrels does not change a model's retrieved ranking. An increase in nDCG after calibration therefore reflects a different evaluation reference, not improved retrieval. The highest-scoring system for early-ranking effectiveness differs from the leader in deeper recall, highlighting the complementary roles of the metrics in Table~\ref{tab:retrieval_ndcg10}.

The MRR@10 ordering is identical across all three qrels configurations (Spearman's correlation and Kendall's $\tau$ both equal 1). This metric treats every positive grade as relevant and therefore does not distinguish contextual usefulness from direct support.

\section{Limitations}
The construction and assessment procedures involve choices that shape how BR-Tax-Law can be used and its results interpreted. The main limitations concern the coverage of relevance judgments, the human review sample, and the temporal alignment of the legal material.

The relevance judgments cover only question--article pairs derived from mapped source citations. Useful uncited articles may therefore remain unjudged, while cited articles may provide context without directly answering the question.

The human review uses a stratified sample that emphasizes pairs assigned low relevance grades by JEV. Consequently, the observed agreement describes this review sample rather than the full candidate population. Calibration is also conditional on these annotations. Inverse-selection weighting accounts for the sampling design when estimating candidate-population probability metrics, but cannot account for missing candidates or systematic annotation differences. The question-cluster bootstrap measures the sensitivity of calibrated labels to resampling the observed questions; it does not establish that the human sample is sufficient or quantify uncertainty in retrieval-system comparisons.

The questions originate from the Federal Revenue Service's 2024 guidance, whereas the compiled legal texts may reflect later amendments. No systematic temporal alignment or legal-validity audit has been completed. Complete articles can also include revoked text, cross-references, and provisions beyond those cited in an answer. The collection is intended for retrieval research and does not establish the current legal validity of an answer or replace professionally verified tax guidance.

\section{Conclusion}
We introduced BR-Tax-Law, a test collection for statutory article retrieval in Brazilian Portuguese. It connects official tax questions to complete legal articles and provides citation-based, automated, and human-mean-calibrated qrels, together with supplementary human annotations. Its main contribution is the resulting retrieval resource, accompanied by documented construction procedures and analyses of the available relevance judgments.

The assessment analyses characterize both the choices and limits of these judgments. Annotators differ in their use of contextual relevance, and improved probability estimates after calibration do not consistently yield better agreement on relevance grades. The consolidated calibrated configuration shows limited sensitivity to resampling, with an average label-change rate of 3.8\%. These findings describe the behavior of the collection's judgments without establishing one configuration as a definitive relevance reference.

The retrieval experiments establish reference results for BM25 and nine embedding models. The seven leading systems retain the same nDCG@10 order across the three primary qrels configurations. For these systems and this metric, citation-based qrels therefore preserve the same system ranking obtained with the more elaborate judgments. By releasing the alternative references alongside the corpus and questions, BR-Tax-Law supports reproducible article-level retrieval evaluation and further investigation of relevance assessment in Portuguese legal search.
\section*{Use of Generative AI}
OpenAI Codex assisted with writing, coding, and data analysis. The authors reviewed its outputs and take responsibility for the final work.
\bibliographystyle{ACM-Reference-Format}
\bibliography{references}
% Appendices retained in source but omitted from the reading copy.
% \appendix
% \onecolumn
% \input{sections/appendix}
\end{document}